\documentclass[conference]{IEEEtran}
\IEEEoverridecommandlockouts
\usepackage[T1]{fontenc}
\usepackage{cite}
\usepackage{amsmath,amssymb,amsfonts,amsthm}
\usepackage{graphicx}
\usepackage{booktabs}
\usepackage{algorithm}
\usepackage{algpseudocode}
\usepackage{xurl}

\newtheorem{property}{Property}
\theoremstyle{definition}
\newtheorem{problem}{Problem}

\newcommand{\R}{\mathbb{R}}
\newcommand{\NumBlocks}{484}

\newcommand{\NumDemMB}{455}

\newcommand{\NumFullSpreadHi}{29}

\newcommand{\NumHistGammaErr}{2.9\times10^{-16}}
\newcommand{\NumHistReps}{3}

\newcommand{\NumHistTimeHi}{85}
\newcommand{\NumHistTimeLo}{63}

\newcommand{\NumKeptErrHi}{1.6}
\newcommand{\NumKeptErrLo}{0.7}

\newcommand{\NumN}{116{,}899{,}344}

\newcommand{\NumRamGB}{32}

\newcommand{\NumRegions}{64}

\newcommand{\NumStaleTwentyFive}{41}

\newcommand{\NumTmChoiceRight}{16}
\newcommand{\NumTmChoiceRuns}{16}

\newcommand{\NumTmErrMax}{13}

\usepackage{eso-pic}
\newcommand{\ieeecopyrightnotice}{%
  \AddToShipoutPictureBG*{%
    \AtPageLowerLeft{%
      \put(\LenToUnit{0.5\paperwidth},\LenToUnit{0.32in}){%
        \makebox[0pt][c]{\parbox{0.86\paperwidth}{\centering\scriptsize
        \copyright~2026 IEEE. Personal use of this material is permitted. Permission from IEEE must be obtained for all other uses, in any current or future media, including reprinting/republishing this material for advertising or promotional purposes, creating new collective works, for resale or redistribution to servers or lists, or reuse of any copyrighted component of this work in other works.\\
        Accepted to the BSD 2026 workshop at the 2026 IEEE International Conference on Big Data (IEEE BigData 2026).}}}}}}

\begin{document}

\title{Short Paper: Reusing Computation to Maintain Earth Embeddings of Dynamic Rasters}

\author{
\IEEEauthorblockN{Adam Nelson-Archer}
\IEEEauthorblockA{\textit{Department of Computer Science} \\
\textit{University of Houston}\\
Houston, USA}
\and
\IEEEauthorblockN{Carlos Ordonez}
\IEEEauthorblockA{\textit{Department of Computer Science} \\
\textit{University of Houston}\\
Houston, USA}
}

\maketitle
\ieeecopyrightnotice

\begin{abstract}
Earth embeddings are dense vector layers that a neural network, the encoder, computes over satellite images,
elevation models and other rasters. Keeping them current is hard because these rasters are large, high-resolution
and refreshed often. A national elevation collection holds more than a hundred billion cells and is re-issued tile by tile, and satellite images of a place are refreshed every few days. Today the layer over a re-issued tile is recomputed in full, at a cost set by its area and resolution, however small the change. With an update every few minutes, recomputation would redo almost all of its work hundreds of times a day.
A convolutional encoder computes each output from the input cells near it, so a change can reach only nearby outputs, known in advance. Although the encoder is not linear, the Gamma summaries of the layer can be corrected exactly from the old and new
values of these outputs. We propose an I/O-efficient algorithm that finds the changed blocks by comparing the
compressed files and recomputes only the parts of the layer that the change can reach. Its result equals a full recomputation, and a cost model predicts which of the two is faster. Reuse pays off for local changes,
and more so for costly encoders and frequent updates, but not when a change covers most of the tile. On the 2012--2025 history of a USGS elevation tile, maintenance is exact, and faster for the re-issues that are local and keep the block layout.
\end{abstract}

\begin{IEEEkeywords}
Earth embeddings, incremental maintenance, convolutional neural networks, Gamma summarization, raster data.
\end{IEEEkeywords}

% ===================================================================
\section{Introduction}
% ===================================================================

An Earth embedding assigns a vector to every cell of a raster, or to every small square of cells. A neural
network, the \emph{encoder}, computes each vector from the raster values around it~\cite{bkpr2025,sfcz2026}.
Google's Satellite Embedding, for example, stores 64 bytes per 10\,m cell per year~\cite{google2025}. Analysts use
the vectors directly for similarity search, and through sums over cells for zonal means, linear models and
principal components~\cite{sfcz2026}. The last three follow from the Gamma matrix of the vectors~\cite{ozc2016}, a
summary of their count, sums and cross-products that can be kept for each region of the raster.

The rasters under these layers are large, high-resolution and revised often. The USGS 3D Elevation Program (3DEP)
publishes the elevation of the United States in one-degree tiles of cells about 10\,m wide, more than a hundred
million cells per tile~\cite{usgs2024}, and embedding models take elevation as input~\cite{jybs2025}. 3DEP
re-issues a tile when new lidar surveys cover it, each time as a whole new file that often differs from the old
one only where the surveys were flown. A layer built on January~1, 2025 from all tiles published by then was
stale on \NumStaleTwentyFive\% of them by September~29, 2026.

Today a materialized layer is recomputed in full when its input changes. Google, for example, recomputed the
whole 2017 layer of its Satellite Embedding when late inputs arrived~\cite{google2025}. The encoder then runs over
every cell of the tile, however few of them changed. If a tile were updated every five minutes, its layer would be
recomputed 288 times a day, almost entirely reproducing unchanged values. Database systems avoid such repeated
work by maintaining views incrementally~\cite{gm1995}, and the Gamma summary is easy to maintain when rows are
inserted or deleted~\cite{ozc2016,ao2022}. A raster update, however, changes values in place, and since a neural
network is not linear, the change of the layer cannot be computed from the change of the input alone. Recomputing
a neural network efficiently as its data change is an open problem~\cite{dblp:conf/dawak/ordonez25}.

We propose to reuse the parts of the layer that an update cannot change. A convolutional encoder computes the vector at each position from a bounded square of cells around it, its receptive field, and a change can reach only the positions
whose receptive field it touches. The vectors stored for all other positions remain exact, as does the summary of
any region that contains none of the reachable positions. We recompute the vectors of the reachable positions from
the new input. Although the network is not linear, each summary that contains them is then corrected exactly, by subtracting their old values and adding the new ones. This pays off for local changes, and more so with costly encoders and frequent updates, but not when a change covers most of the tile. Once the change is found, a cost model tells these cases apart.

Krypton~\cite{nkp2019} showed this locality and used it to re-run a CNN after a change to one patch of an image,
keeping the output of every network layer in main memory. DeltaCNN~\cite{pttk2022} skips small changes in video
frames and accepts the resulting error. We instead keep the embedding layer and its summaries exact, for rasters
stored on disk and updated by whole new files. Attention-based encoders~\cite{yluh2025}, in which one changed cell
can change every output that the attention spans, are out of scope. We validate our algorithm on the full
2012--2025 history of one 3DEP tile with two convolutional encoders, whose weights are random, since exactness,
I/O and cost do not depend on them.

This paper makes the following contributions:
\begin{itemize}
\item An I/O-efficient algorithm that maintains a convolutional embedding layer stored on disk, and the Gamma
  summaries of its regions, after a re-issue. It recomputes only the chunks whose input meets a changed block,
  reads each block it needs once, and its result equals a full recomputation.
\item Exact maintenance of the Gamma summaries under a nonlinear encoder, from the old and new rows of the
  reachable positions.
\item Change detection that compares the compressed blocks of two files with the same block layout without
  decoding them.
\item A cost model that decides, before the encoder runs, whether maintenance or full recomputation is faster.
\item An account of what exact reuse must keep for each kind of encoder, from the update alone to the whole tile,
  and of the parts of an older layer that remain exact.
\end{itemize}

% ===================================================================
\section{Definitions}\label{sec:defs}
% ===================================================================

The terms below are used in the rest of the paper, and Table~\ref{tab:terms} gives their values in our
experiments.

\subsection{Grid, Cells, Tiles and Blocks}\label{sec:raster}
A raster is a grid of square \emph{cells} that hold one value each, here an elevation. A large raster is
published as \emph{tiles}, separate files over fixed areas. We process one tile at a time, call it $X$, and write
$N$ for its number of cells. The file stores $X$ as square \emph{blocks} of cells, each compressed separately, and
the block is the unit of storage and of transfer from disk. A tile is published in \emph{versions}
$X_0,X_1,\dots$. A \emph{re-issue} replaces the file but keeps the grid, and $X_{t+1}=X_t+\Delta$, where the
\emph{update} $\Delta$ changes values in place. Its \emph{support} $S(\Delta)$ is the set of cells where $\Delta$
is not zero (Fig.~\ref{fig:versions}).

\subsection{Encoder, Positions and Chunks}\label{sec:encoder}
The encoder is a CNN $f=f_L\circ\cdots\circ f_1$ that outputs vectors of $d$ values, and each of its $L$
\emph{network layers} applies a convolution followed by a pointwise function such as ReLU. Its output has one
\emph{position} $q$ for each $g\times g$ square of cells, where $g$ is the product of the strides, and a tile has
$n\approx N/g^2$ positions. The \emph{embedding layer} $E=f(X)$ holds a vector $e_q\in\R^d$ for each position. The
vector $e_q$ depends only on its \emph{receptive field}, a square of $2R+1$ cells on a side around $q$. The
encoder runs on a GPU in \emph{chunks}, squares of positions computed together. The chunk is the unit of
computation, just as the block is the unit of storage. A chunk is computed from its \emph{window}, the cells that
its receptive fields cover.

\subsection{Rows, Regions and Summaries}\label{sec:summaries}
With each position we store a \emph{row} $z_q=[e_q;y_q]$, where $y_q$ holds the mean elevation and the relief
(maximum minus minimum) of the cells under $q$, as targets to regress on the embedding. The $n$ rows are the
data set that the summaries describe. The tile is divided into square \emph{regions} $\Omega$ of positions, and
each region keeps the summary $\Gamma_\Omega=\sum_{q\in\Omega}\tilde z_q\tilde z_q^T$ of the count, sums and
cross-products of its rows~\cite{ozc2016}, where $\tilde z_q=[1;z_q]\in\R^p$ and $p=d+3$. Means, covariances,
principal components and least-squares fits over any set of regions follow from the sum of their summaries in
$O(p^3)$ time, independent of $n$.

\begin{table}[t]
\caption{The terms of Section~\ref{sec:defs} and their values in the experiments}
\label{tab:terms}
\centering\footnotesize
\setlength{\tabcolsep}{4pt}
\begin{tabular}{@{}ll@{}}
\toprule
term & value in the experiments\\
\midrule
tile $X$ & 3DEP tile \texttt{n47w122}, one degree on a side\\
cell & one elevation; 1/3 arc-second, about 10\,m\\
$N$ & $10{,}812\times10{,}812=\NumN$ cells\\
versions $X_t$ & files published in 2012, 2018, 2021, 2022, 2025\\
block & $512\times512$ cells, \NumBlocks{} per tile ($256\times256$ in 2018)\\
$d$, $p$ & 64, 67\\
medium encoder & $L=8$; $g=8$, $R=22$ cells; $n=1{,}352^2$ positions\\
deep encoder & $L=13$; $g=32$, $R=110$ cells; $n=338^2$ positions\\
chunk & positions over $1{,}024\times1{,}024$ cells; 121 per tile\\
region $\Omega$ & positions over 1/8 of the tile on a side; \NumRegions{} per tile\\
\bottomrule
\end{tabular}
\end{table}

\subsection{Problem Statement}
\begin{problem}[Maintenance after a re-issue]\label{prob:reuse}
Given versions $X_t$ and $X_{t+1}$ of a tile as files, the rows of version $t$ on disk and its summaries, compute
those of version $t+1$ so that they equal a full recomputation, reusing what the update cannot change and never
holding a whole version in main memory.
\end{problem}
We require equality so that a maintained layer is the layer of a named version, and no error accumulates over a
chain of re-issues.

% ===================================================================
\section{Contribution: Reuse in Recomputation}\label{sec:ours}
% ===================================================================

\subsection{The Default Algorithm: Full Recomputation}
The default algorithm treats a re-issue as a new tile. One pass decodes all blocks of the new file, runs the
encoder on all chunks, and rewrites the $n$ rows and the summaries. It takes $O(N)$ time, since the encoder does a
fixed number of operations per cell. If the chunks are visited in raster order and main memory keeps one
\emph{band of blocks}, those under the windows of one line of chunks, each block is decoded once.

\subsection{What an Update Can Reach}
Let $S_0=S(\Delta)$, and let $S_l$ be the entries of the output of network layer $l$ that read an entry of
$S_{l-1}$, the projective field of Krypton~\cite{nkp2019}.
\begin{property}[Locality~\cite{nkp2019}]\label{prop:local}
For every $l$, the output of the first $l$ network layers, $f_l\circ\cdots\circ f_1$, changes only on $S_l$.
\end{property}
By induction on $l$: if $q\notin S_l$, nothing that network layer $l$ reads for $q$ changed. For our encoders, whose kernels are $3\times3$ with stride 1 or 2 except a final $1\times1$, $S_L$ holds exactly the positions whose receptive field (Section~\ref{sec:encoder}) meets the support, that is, whose first cell lies within $R$ cells of it in each direction. We call $S_L$ the
\emph{reachable} positions. They follow from the support and the shape of the network, and no row outside them
changes. A contiguous change adds a border of width $R$, but the same number of changed cells scattered over the
tile can reach most positions. Since the encoder runs on whole chunks, the work follows the chunks whose window
meets the support.

\subsection{Correcting the Summaries}
$\Gamma$ is a sum over rows, and since the rows are not linear in the input, those that an update changes must be
computed again. $\Gamma$ is then maintained like a view, by deleting their old values and inserting the new ones.
\begin{property}[Summary delta]\label{prop:gamma}
For every region $\Omega$,
\[
\Gamma_\Omega(X+\Delta)=\Gamma_\Omega(X)+\sum_{q\in\Omega\cap S_L}\big(\tilde z'_q\tilde z'^T_q-\tilde z_q\tilde z_q^T\big),
\]
where $\tilde z'_q$ is computed from $X+\Delta$.
\end{property}
Rows can be removed from a sum $\Gamma_\Omega$~\cite{ao2022}, and outside $S_L$ neither $e_q$
(Property~\ref{prop:local}) nor $y_q$ changes, since the cells under $q$ lie in its receptive field. Only the
regions that meet $S_L$ can change, and their models are then recomputed from the corrected summaries.

\subsection{Optimization: Finding the Change Without Decoding}
A re-issue arrives as a whole new file, not as $\Delta$, and decoding both versions to find $S(\Delta)$ reads
every block twice. When the two files share the block layout, data type, compression and predictor, equal
compressed bytes decode to equal cells, and every changed cell lies in a block whose bytes differ. Flagging a
block that also holds unchanged cells is safe, because Property~\ref{prop:local} holds for any superset of
$S(\Delta)$. If the layouts differ, both versions are decoded.

\begin{algorithm}[t]
\caption{Maintain a tile after a re-issue}\label{alg:maintain}
\begin{algorithmic}[1]
\Require $X_t,X_{t+1}$: files of blocks over $N$ cells; the $n$ rows $z_q$ of $X_t$ on disk; $\Gamma_\Omega$ in memory
\Ensure the rows and summaries of $X_{t+1}$
\State $\mathcal{F}\gets$ blocks whose bytes differ \Comment{or decode both files}
\State $\mathcal{C}\gets$ chunks whose window meets a block of $\mathcal{F}$
\For{each chunk $j\in\mathcal{C}$, in raster order}
  \State read the window of $j$ in $X_{t+1}$ \Comment{band cached}
  \State $Z'\gets$ rows of $j$ computed from the window
  \State $Z\gets$ old rows of $j$, read from disk
  \For{each region $\Omega$ meeting $j$}
    \State $\Gamma_\Omega\gets\Gamma_\Omega+\sum_{q\in j\cap\Omega}(\tilde z'_q\tilde z'^T_q-\tilde z_q\tilde z_q^T)$
  \EndFor
  \State write $Z'$ over $Z$
\EndFor
\end{algorithmic}
\end{algorithm}

\subsection{The Algorithm, Its Complexity and a Cost Model}
Algorithm~\ref{alg:maintain} solves Problem~\ref{prob:reuse} for one tile. In raster order, it visits the chunks
whose window meets a flagged block, and caches one band of blocks so that it reads each block it needs once. By
Properties~\ref{prop:local} and~\ref{prop:gamma}, every row it does not recompute is unchanged and every summary it
corrects is exact, so its result equals a full recomputation. If it recomputes $c'=|\mathcal{C}|$ of the $c$ chunks of the tile,
the encoder takes $O(Nc'/c)$ time instead of $O(N)$, and detection adds one scan of the compressed bytes of both
files, or a decoding of both when their layouts differ. In main memory it holds one band of blocks, the rows of
one chunk and the summaries.

Maintenance pays off when the work it skips outweighs detection and the removal of old rows. A full pass that reads $b$ blocks and computes $c$ chunks takes time
$\mu_bb+\mu_cc$, with $\mu_b$ the time to read one block and $\mu_c$ the time to compute one chunk, write its rows
and add them to $\Gamma$. If detection takes $t_d$, and maintenance reads $b'$ blocks and recomputes $c'$ chunks,
maintenance is faster when
\begin{equation}\label{eq:decide}
t_d+\mu_bb'+(\mu_c+\mu_m)c'<\mu_bb+\mu_cc,
\end{equation}
with $\mu_m$ the time to read the old rows of a chunk and remove them from $\Gamma$. Comparing bytes gives $b'$ and $c'$ in under half a second, so~(\ref{eq:decide}) can be checked before any decoding.

\subsection{What Reuse Needs}
For an affine encoder and the count and sums of $e_q$, the update suffices, since each sum changes by the linear
part of the encoder applied to the update. Cross-products, which $\Gamma$ keeps for principal components and
linear models, also need the old rows of the reachable positions, which is why we store the rows. A nonlinear
local encoder, such as a CNN with ReLU, needs the input within $2R$ of the change, since a reachable position lies
within $R$ of it and reads $R$ cells further. An encoder with a global operator, such as a normalization over the
tile, needs the entire tile. A layer several versions old remains exact outside the positions that the union of
later updates can reach, so a user knows, without running the encoder, which of its rows and regions to trust.

\begin{figure}[t]
\centering
\includegraphics[width=0.88\columnwidth]{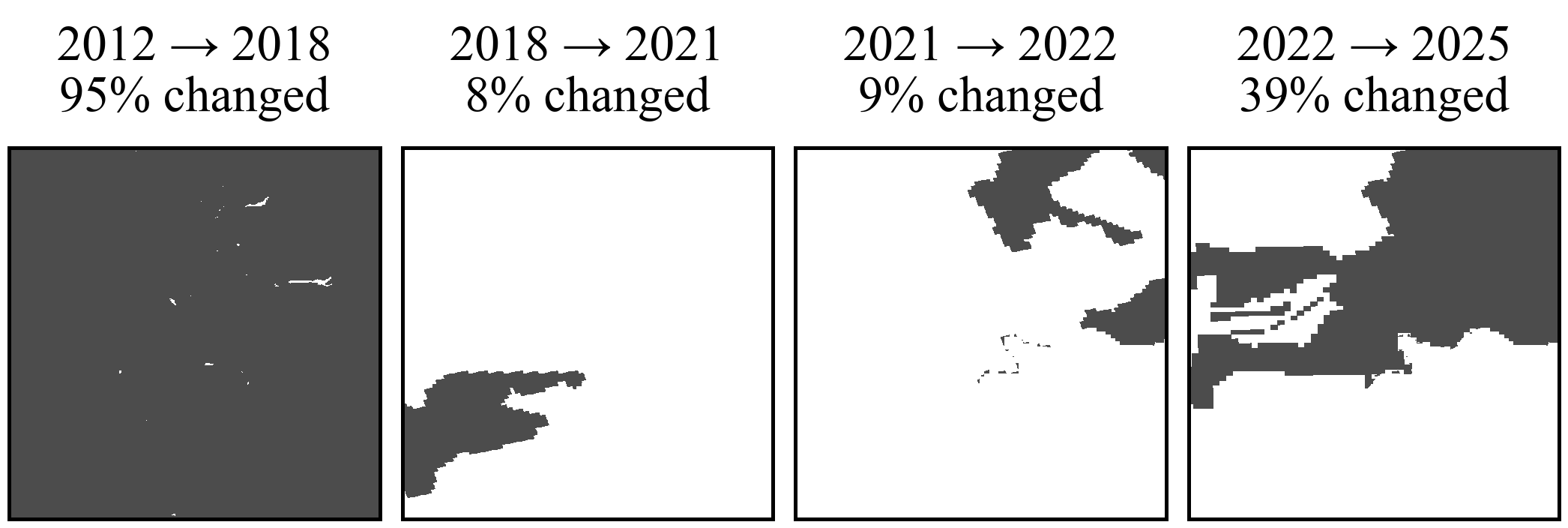}
\caption{Cells of tile \texttt{n47w122} changed by each re-issue (dark: a $16\times16$ group of cells holds a
changed cell).}
\label{fig:versions}
\end{figure}

% ===================================================================
\section{Experimental Evaluation}\label{sec:exp}
% ===================================================================

\subsection{Hardware and Software}
The hardware is one workstation with an 8-core AMD Ryzen~7 2700X CPU, \NumRamGB{}\,GB of RAM, an NVIDIA RTX~4070
GPU with 12\,GB of memory, and a 1\,TB NVMe SSD. The software is Python~3.12 with the libraries PyTorch~2.5.1,
which runs the encoders on the GPU, and GDAL~3.9 through rasterio, which reads the compressed files. Our code is
eight Python modules of about 3,800 lines that implement Algorithm~\ref{alg:maintain}, full recomputation, the
experiments and the tables. On the GPU it uses deterministic algorithms with TF32 disabled. Each pass runs in its
own process, and we report the median of \NumHistReps{} runs. Because the operating system's file cache was not
bounded, the times measure decoding and computation, not transfers from the SSD.

\subsection{Data}
The data are the five versions of 3DEP tile \texttt{n47w122}~\cite{usgs2024}, around Mount Rainier, an area we
explored with transitive closure in earlier work~\cite{neo2026}. Table~\ref{tab:terms} gives the value of each term
of Section~\ref{sec:defs}. Each version $X_t$ is a file of $N$ cells, up to \NumDemMB{}\,MB on disk, from which
each encoder computes $n$ rows. The medium and deep encoders keep the same random weights for every version.
Fig.~\ref{fig:versions} shows the cells that each re-issue changed. The first changed almost every cell, most of
them by less than a millimeter. The other three are local, with newer lidar replacing older sources over part of
the tile and changing elevations by meters. The 2022 and 2025 files keep the block layout, and comparing their
bytes flags exactly the blocks that hold a changed cell. The 2018 file has smaller blocks, so the 2018 and 2021
re-issues are decoded.

\begin{table}[t]
\caption{Maintenance against full recomputation of the layer after each re-issue: time in seconds}\label{tab:history}
\centering\footnotesize
\setlength{\tabcolsep}{3.5pt}\begin{tabular}{@{}lrlrrrrr@{}}
\toprule
& & & & \multicolumn{4}{c}{time (seconds)}\\
\cmidrule(lr){5-8}
& changed & change & chunks & \multicolumn{2}{c}{medium} & \multicolumn{2}{c}{deep}\\
\cmidrule(lr){5-6}\cmidrule(lr){7-8}
re-issue & cells (\%) & found by & recomp.\ $c'$ & full & maint. & full & maint.\\
\midrule
2018 & 95 & decoding & 121 & 6.1 & 13.5 & 8.0 & 17.0\\
2021 & 8 & decoding & 33 & 6.0 & 9.3 & 7.6 & 11.3\\
2022 & 9 & bytes & 53 & 6.3 & 4.2 & 7.2 & 4.6\\
2025 & 39 & bytes & 73 & 6.4 & 5.5 & 8.7 & 6.3\\
\bottomrule
\end{tabular}
\\[3pt]\parbox{\columnwidth}{\scriptsize Each re-issue of tile \texttt{n47w122} (year of the new version) is maintained from the previous one. Changed cells: share of the tile. Found by comparing compressed bytes, or by decoding both files. Chunks recomputed: $c'$ of $c=121$. Medium and deep: encoders with receptive fields 45 and 221 cells on a side. Full: recomputation; maint.: maintenance, detection included. Medians of 3 runs, one band of blocks cached.}
\end{table}

\subsection{Exactness}
We maintain the layers of both encoders through the four re-issues in sequence. Every maintained layer equals a
full recomputation of its version bit for bit, and the summaries agree to a relative error of
$\NumHistGammaErr$, due to the order of floating-point additions. Keeping the old layer $E$ instead of the new
$E'$ would give an error of \NumKeptErrLo{} to \NumKeptErrHi\% for our random-weight encoders, measured as
$\|E'-E\|/\|E-\bar E\|$ with $\bar E$ the mean vector of $E$.

\subsection{Time and the Cost Model}
Table~\ref{tab:history} compares maintenance with full recomputation for each re-issue. When a re-issue keeps the
block layout, detection takes under half a second, and maintenance takes \NumHistTimeLo{} to \NumHistTimeHi\% of
the time of a full recomputation. The saving is smaller than the share of chunks skipped, since maintenance also
reads and removes the old rows of each chunk and decodes the blocks under overlapping windows. When the layout
changes, decoding both versions takes about as long as a full pass with a band of blocks cached, so recomputation is faster. Without the band cached, recomputation is still faster for the global 2018 re-issue, but maintenance is faster for the 2021 one. Fitted on the full passes and the 2018 re-issue, the cost model predicts the other maintenance times, detection
excluded, within \NumTmErrMax\%. With the measured detection time, inequality~(\ref{eq:decide}) predicted the faster option in \NumTmChoiceRight{} of \NumTmChoiceRuns{} cases (two encoders, four re-issues, with and without a band of
blocks cached), four of which were used to fit $\mu_m$. Runs of the same full pass varied by up to
\NumFullSpreadHi\%, but in no case did the runs of maintenance and recomputation overlap.

% ===================================================================
\section{Conclusions and Future Work}\label{sec:conc}
% ===================================================================

The positions that an update can reach are known before the encoder runs, and recomputing only the chunks that
hold them keeps a convolutional embedding layer and its Gamma summaries exact. Maintenance saved time whenever a re-issue was local and kept the block layout. For our inexpensive encoders
with a band of blocks cached, a global re-issue or a change of layout made recomputation faster, and the cost model predicted the faster option in every case. By~(\ref{eq:decide}), for the same chunks recomputed, the time saved grows
with the time to compute a chunk, and the total saving with the number of updates. Future work is to train an
encoder on the tiles and measure how much its layer moves, and to maintain one layer across many adjacent tiles.

\section*{Acknowledgment}
The authors acknowledge the use of Claude (Anthropic) to build out the code of the experiments.

\bibliographystyle{IEEEtranS}
\bibliography{db}

\end{document}